# IPTCD: A CMOS Image Sensor Architecture for In-Pixel Temporal Change Detection

Md Rahatul Islam Udoy[1], Cagan Ikikardes[2], Sumeet Kumar Gupta[3], Deep Jariwala[4], and Ahmedullah Aziz[1*]

[1]Department of Electrical Engineering and Computer Science, University of Tennessee, Knoxville, TN 37996, USA

[2]Electronics Engineering, Sabancı University, 34956 Istanbul, Türkiye

[3]Elmore Family School of Electrical and Computer Engineering, Purdue University, West Lafayette, IN 47907, USA

[4]Electrical & Systems Engineering, University of Pennsylvania, Philadelphia, PA 19104, USA

*Corresponding Author's Email: aziz@utk.edu.

***Abstract—*** **Detecting temporal changes at the pixel level can reduce unnecessary data movement by identifying changes before complete image information is transferred to downstream processing circuitry. In this work, we present IPTCD, a CMOS image sensor architecture for in-pixel temporal change detection that integrates photodetection, thresholding, state storage, temporal comparison, and event generation within a two-layer pixel structure. We design the pixel-level processing circuitry using 14-nm FinFET devices and evaluate its operation in HSPICE. A vertically integrated two-layer organization separates the sensing and computation functions, resulting in an estimated pixel pitch of 1.38 μm × 1.83 μm and a geometric fill factor of approximately 38% based on floorplan calculations. For a simulated sensing-cycle duration of 18 μs, the average in-pixel processing energy is approximately 78.3 pJ per cycle, with a quiescent power consumption of 42 nW per pixel. Monte Carlo analysis using 10,000 samples shows pixel decision-threshold standard deviations ranging from 10.4 to 20.4 mV under the considered process-variation conditions. These results demonstrate a circuit-level approach to integrating temporal-change detection directly into CMOS image sensors.**

## I. INTRODUCTION

An event in imaging represents a meaningful temporal change in the observed scene. In many vision applications, most pixels remain unchanged between successive observations, while only a subset of the scene contains new information [1], [2]. Detecting these changes allows the sensing system to focus on temporally relevant information instead of repeatedly processing unchanged image content [1], [3]. This is particularly important for applications that require fast response, reduced data movement, and efficient processing of dynamic scenes such as autonomous navigation [4], robotics [5], surveillance [6], high-speed object tracking [7], and machine vision [8].

In a conventional frame-based imaging system used for event detection, the pixel array first captures the scene as analog intensity information [9], [10], [11]. The pixel outputs are then transferred to column-level circuitry, where additional processing converts these signals into multi-bit digital pixel values [12], [13], [14]. The complete frame is then transferred to downstream or off-chip processing hardware, where an event-detection algorithm evaluates the temporal change between successive observations [15]. Although this approach provides complete image information, an event decision is obtained only after the sensed data pass through the readout, conversion, transfer, and processing stages. This separation between sensing and event extraction introduces several limitations. First, the photodiode information remains in the analog domain through part of the readout path and is therefore susceptible to readout noise and other circuit nonidealities before digitization [16]. Second, the sequential sensing, readout, conversion, and processing stages increase the time required before a temporal change can be identified [17], [18]. Third, conventional frame-based processing transfers multi-bit pixel information even when only a small fraction of the scene has changed. This increases the required data bandwidth and can create a data-transfer bottleneck as image resolution and frame rate increase [19], [20].

Moving part of the processing into the pixel provides a direct way to reduce these overheads [17]. If the temporal-change decision is made close to the sensing element, the pixel can locally determine whether its sensed state has changed before complete frame data are transferred downstream. This reduces the dependence on long analog signal paths and decreases the amount of information that must be moved through the sensor readout hierarchy. It can also reduce the latency associated with sequential off-pixel processing. These advantages motivate the development of image sensors that combine photodetection with local event-generation capability.

Several approaches have been explored to incorporate event-related processing within the pixel. Designs based on phase-transition materials (PTMs) can provide compact switching behavior [21], but they require integration of nonstandard materials with CMOS circuitry. PTM devices can also exhibit device-to-device variability and temperature-dependent transition characteristics, which complicate process integration, calibration, and stable operation across varying conditions. CMOS-only implementations avoid these material-integration concerns. However, existing CMOS approaches such as [22], [23], and [24] employ dedicated comparator-based decision circuitry, introducing additional circuit complexity and pixel-area overhead. This area overhead is particularly important in image sensors because additional circuitry can reduce the area available for the photodiode and therefore affect the geometric fill factor.

These limitations motivate a CMOS-only temporal change detection pixel that can perform a local temporal decision using a compact transistor-stack comparator and without relying on additional emerging-material devices. We propose an in-pixel temporal change detection (IPTCD) image sensor architecture. Throughout this work, event detection refers to identifying changes between successive thresholded pixel states, rather than the asynchronous temporal-contrast detection employed in conventional dynamic vision sensors (DVSs).

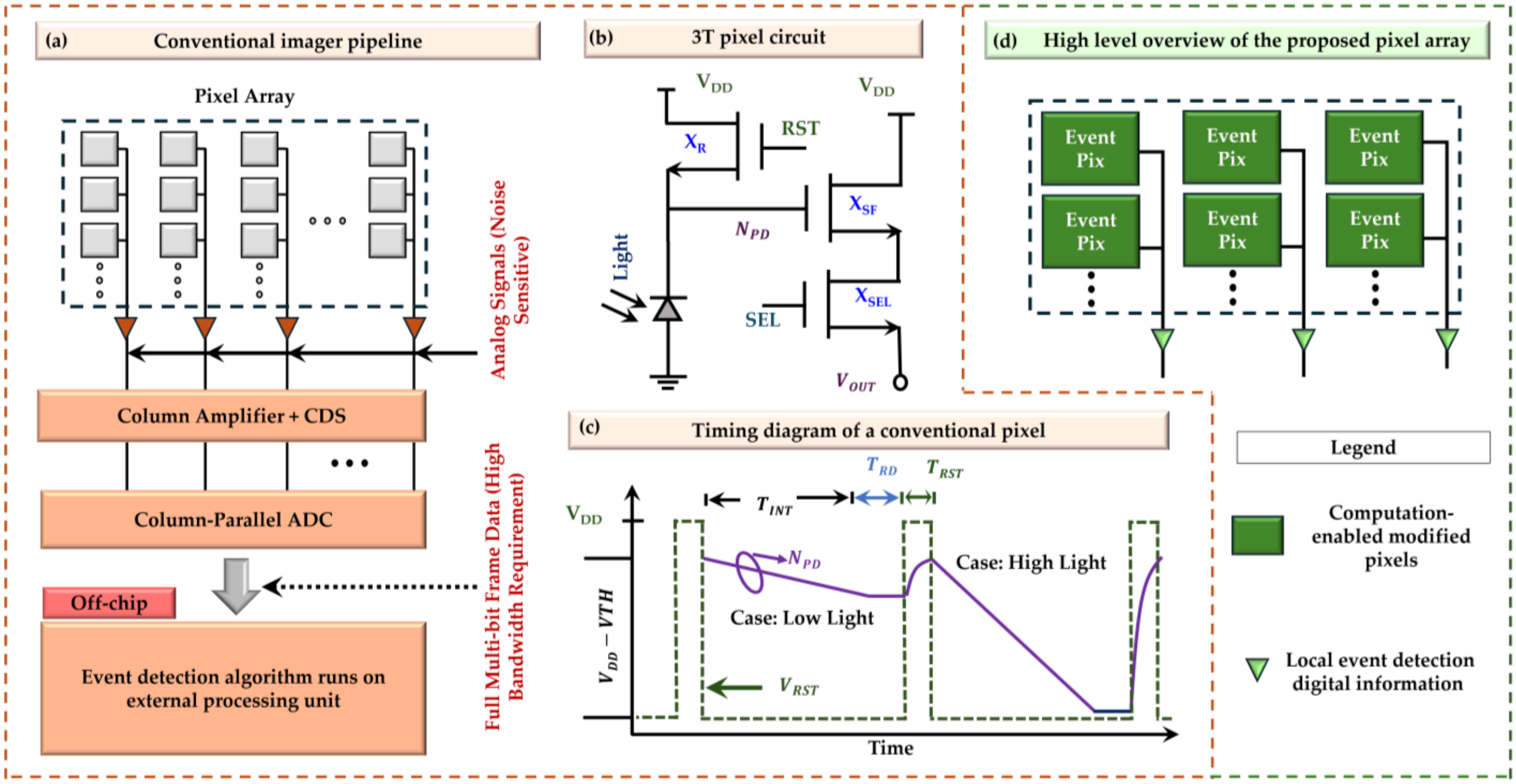

**Fig. 1. Conventional imaging pipeline and high-level overview of the proposed IPTCD architecture. (a)** Conventional imager employing column-level amplification, correlated double sampling (CDS), analog-to-digital conversion, and off-chip event detection. **(b)** Conventional 3T active-pixel sensor circuit. **(c)** Representative timing diagram of the 3T pixel showing the integration ($T_{INT}$), read ($T_{RD}$), and reset ($T_{RST}$) phases under low- and high-light conditions. **(d)** High-level overview of the proposed pixel array, where computation-enabled pixels locally generate digital temporal change detection information.

The main contributions of this work are:

- We propose a CMOS-only in-pixel temporal change detection architecture implemented using 14-nm FinFET devices and evaluated in HSPICE.
- We investigate the pixel decision-threshold characteristics under different transistor configurations and applied tuning voltages.
- We develop a two-layer array organization and estimate its physical footprint, geometric fill factor, energy, and sensitivity to transistor threshold-voltage variation.

The remainder of this paper is organized as follows. Section II presents the background and high-level overview of the proposed architecture. Section III describes the circuit configuration, operating sequence, and pixel-threshold tuning mechanisms. Section IV presents the array-level organization and estimated physical implementation. Section V evaluates the energy estimation and process variation. Section VI compares the proposed design with representative prior event-detection pixels. Finally, Section VII concludes the paper.

## II. Background and Overview

Conventional CMOS image sensors typically acquire intensity information at the pixel level and perform most signal processing outside the pixel array [25], [26], [27]. A representative signal path is shown in Fig. 1(a). The analog pixel outputs are transferred through column-level readout circuitry, followed by amplification, correlated double sampling (CDS), and analog-to-digital conversion. The resulting multi-bit pixel data are then processed to extract application-level information. For event-detection tasks, this approach requires the sensor to read and transfer pixel values even when the scene does not contain a relevant temporal change. As a result, event detection can require repeated movement and processing of full-frame data rather than only the information associated with a detected event.

Fig. 1(b) illustrates the conventional 3-transistor (3T) active-pixel sensor, consisting of a photodiode and three transistors: reset ($X_R$), source-follower ($X_{SF}$), and row-select ($X_{SEL}$). The corresponding timing diagram is shown in Fig. 1(c). By modifying the conventional 3T pixel circuit, we propose the IPTCD architecture to enable pixel-level event detection. As illustrated at a high level in Fig. 1(d), the proposed architecture uses computation-enabled pixels that provide local digital event information. This reduces the dependence on downstream processing of conventional pixel outputs.

## III. IPTCD Pixel Circuit Design

### *A. Circuit Configuration*

We design the proposed IPTCD pixel and evaluate its operation in HSPICE, an industry-standard circuit simulator [28]. The circuit configuration is shown in Fig. 2(a). The reset transistor was simulated using 65-nm bulk CMOS technology, while the pixel-processing circuitry was simulated using 14-nm FinFET technology. For transistor sizing, $X_{P1}$ and $X_{P2}$ employ four fins each, while $X_{N1}, X_{N2}, X_{TSP}, X_{TSN}$ and $X_{TR}$ employ seven fins each. $X_{P3}, X_{N3}$, and all inverter transistors, including those in the storage stage, employ one fin each. In the XOR circuit, all four PMOS transistors employ five fins each, while two NMOS transistors employ one fin each and the remaining two employ seven fins each.

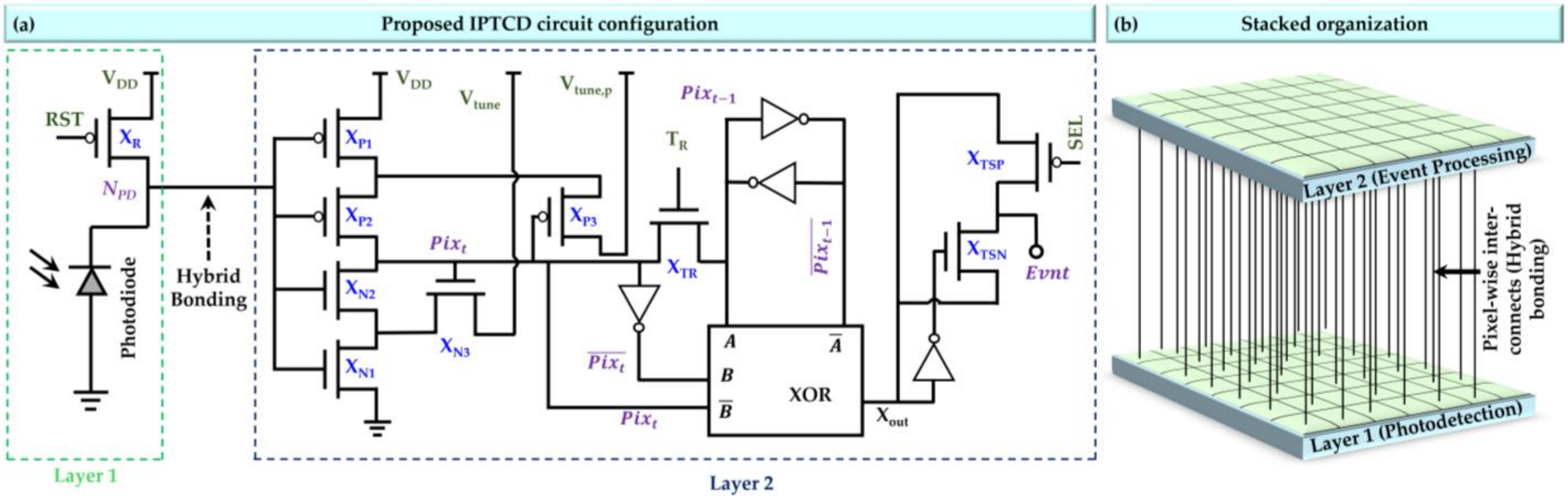

**Fig. 2. Proposed in-pixel temporal change detection (IPTCD) circuit schematic and stacked architecture. (a)** The photodiode signal is converted into the binary pixel value $Pix_t$ using the tunable threshold circuitry, while the previous pixel value $Pix_{t-1}$ is retained in the storage stage. The current and previous binary values are compared by an XOR logic block, producing $X_{out}$, which drives the event output through the SEL-controlled output stage. **(b)** Two-layer stacked organization with pixel-wise hybrid-bonding interconnects between the photodetection and event-processing layers.

The pixel combines the photodetection front end with a tunable thresholding circuit, a 1-bit static memory, an XOR-based change-detection stage, and a selectable output network. The photodiode and reset device form the sensing front end in Layer 1, while the remaining circuitry is placed in Layer 2 to perform pixel-level decision, storage, and event generation (Fig. 2(b)). We intentionally keep the device count in Layer 1 low so that a larger portion of the pixel area can be allocated to the photodiode, thereby improving the fill factor (the ratio of photosensitive area to the total pixel area). This partitioning shifts most of the computational circuitry to Layer 2 while preserving the light-sensitive area in Layer 1. The proposed stacked architecture assumes backside illumination (BSI), allowing incident light to reach the photodiode in Layer 1 without passing through the processing circuitry in Layer 2. It also considers a 65-nm bulk CMOS process for Layer 1 and a 14-nm FinFET process for Layer 2. Such 65/14-nm heterogeneous integration has been experimentally demonstrated in a fabricated stacked CMOS image sensor [29].

The sensing front end consists of the photodiode and the PMOS reset transistor $X_R$. The photodiode generates the analog sensing node $N_{PD}$, while $X_R$ connects $N_{PD}$ to $V_{DD}$ during reset. $N_{PD}$ directly drives the tunable thresholding circuit in Layer 2. Unlike a conventional pixel, the analog photodiode voltage is therefore processed locally instead of being directly forwarded to a conventional analog readout chain.

The thresholding circuit is formed by the stacked PMOS and NMOS transistors $X_{P1}$, $X_{P2}$, $X_{N1}$, and $X_{N2}$, together with the tuning devices controlled by $V_{tune}$ and $V_{tune,P}$, as shown in Fig. 2 (a). This stage compares $N_{PD}$ with an effective switching threshold and converts the analog photodiode voltage into the digital pixel state $Pix_t$. The threshold can be adjusted through the transistor configuration and the applied tuning voltages, which is discussed separately in Section III-C.

The current digital state $Pix_t$ is connected to both the change-detection logic and the storage stage. $X_{TR}$, controlled by $T_R$, serves exclusively as the write-access transistor for the 1-bit static memory formed by cross-coupled inverters. $X_{TR}$ employs seven fins, whereas each NMOS and PMOS transistor in the cross-coupled inverters employs one fin. During the storage phase, $X_{TR}$ transfers $Pix_t$ to the memory, while the stored state $Pix_{t-1}$ and its complementary output are directly accessed by the XOR logic during the read phase without activating $X_{TR}$. Thus, the circuit employs separate write and read paths, avoiding conventional SRAM bitline-related read disturb. The thresholding stage similarly provides the required complementary form of $Pix_t$. The XOR stage compares $Pix_t$ with $Pix_{t-1}$ and generates $X_{out}$. Thus, $X_{out}$ represents whether the current thresholded pixel state differs from the previously stored state. The output network then transfers the evaluated result to *Evnt* under the control of SEL. The output stage uses complementary PMOS and NMOS conduction paths so that the evaluated logic level can be transferred without the threshold-voltage degradation associated with a single pass device. This structure allows *Evnt* from individual pixels to be accessed through the shared array-level readout network.

### *B. Circuit Operation*

We simulate the transient operation of the IPTCD pixel in HSPICE over five consecutive sensing cycles using transistor models from the Predictive Technology Model [30], as shown in Fig. 3. The reset transistor is separately simulated using the IBM 65-nm 10LPe CMOS model [31], [32]. Each cycle consists of $T_{INT}$, $T_{RD}$, $T_{STR}$, and $T_{RST}$. During $T_{INT}$, RST keeps $X_R$ turned off and $N_{PD}$ decreases according to the incident light. The thresholding circuit responds to $N_{PD}$ and determines $Pix_t$ according to whether $N_{PD}$ has crossed $V_{REF}$. In the simulation shown in Fig. 3, $V_{REF}$ is 0.35 V. During $T_{RD}$, SEL enables the evaluated event information at *Evnt*. $T_R$ is subsequently asserted during $T_{STR}$ to transfer $Pix_t$ through $X_{TR}$ and update the stored state $Pix_{t-1}$. Finally, RST turns on $X_R$ during $T_{RST}$ and restores $N_{PD}$ toward $V_{DD}$ for the next sensing cycle. Cycle 1 serves as the initialization cycle. $N_{PD}$ remains above $V_{REF}$ and $Pix_t$ remains low. Since $Pix_{t-1}$ does not yet represent a valid previous-cycle pixel state, the *Evnt* output in Cycle 1 is not used as a valid temporal comparison. $T_R$ is then asserted during $T_{STR}$, storing the Cycle-1 value of $Pix_t$ as $Pix_{t-1}$. Valid event detection therefore begins from Cycle 2.

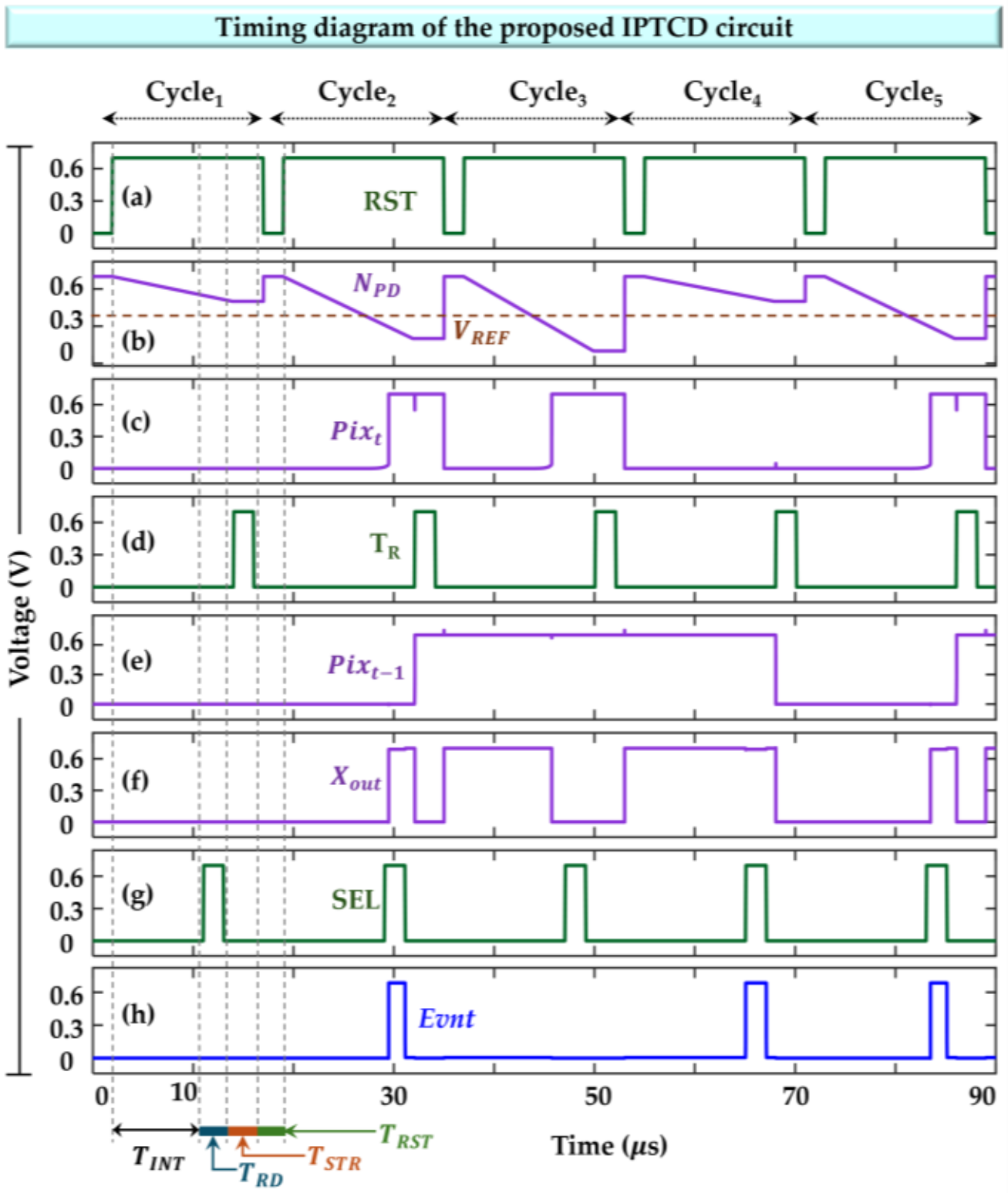

**Fig. 3. Simulated timing diagram of the IPTCD circuit over five consecutive cycles,** showing **(a)** reset signal RST, **(b)** photodiode node voltage $N_{PD}$ with the reference voltage $V_{REF}$, **(c)** current binary pixel value $Pix_t$, **(d)** transfer control signal $T_R$, **(e)** stored previous-cycle pixel value $Pix_{t-1}$, **(f)** XOR output $X_{out}$, **(g)** row-select signal SEL, and **(h)** event output *Evnt*. The timing sequence includes the integration ($T_{INT}$), read ($T_{RD}$), storage ($T_{STR}$), and reset ($T_{RST}$) phases.

During Cycle 2, $N_{PD}$ decreases below $V_{REF}$, causing $Pix_t$ to transition high. At this point, $Pix_{t-1}$ still holds the low state stored from Cycle 1. $Pix_t$ and $Pix_{t-1}$ are therefore different, and the XOR asserts $X_{out}$. When SEL is enabled during $T_{RD}$, this change appears as a high pulse at *Evnt*. $T_R$ is subsequently asserted and updates $Pix_{t-1}$ with the high $Pix_t$ value. In Cycle 3, $N_{PD}$ again crosses $V_{REF}$ and produces a high $Pix_t$. However, $Pix_{t-1}$ already stores the high state from Cycle 2. The two XOR inputs therefore represent the same pixel state during evaluation, and no event pulse appears at *Evnt*. The opposite transition occurs in Cycle 4. Here, $N_{PD}$ remains above $V_{REF}$, resulting in a low $Pix_t$, while $Pix_{t-1}$ still retains the high state stored from Cycle 3. The mismatch causes $X_{out}$ to assert, and SEL transfers the result to *Evnt* during $T_{RD}$. $T_R$ then updates $Pix_{t-1}$ to the new low state. In Cycle 5, $N_{PD}$ again falls below $V_{REF}$ and $Pix_t$ returns high. Since $Pix_{t-1}$ is low at the time of comparison, $X_{out}$ is asserted and another event pulse appears at *Evnt*. Therefore, after the initialization cycle, *Evnt* is generated only when the thresholded state $Pix_t$ differs from the stored previous-cycle state $Pix_{t-1}$.

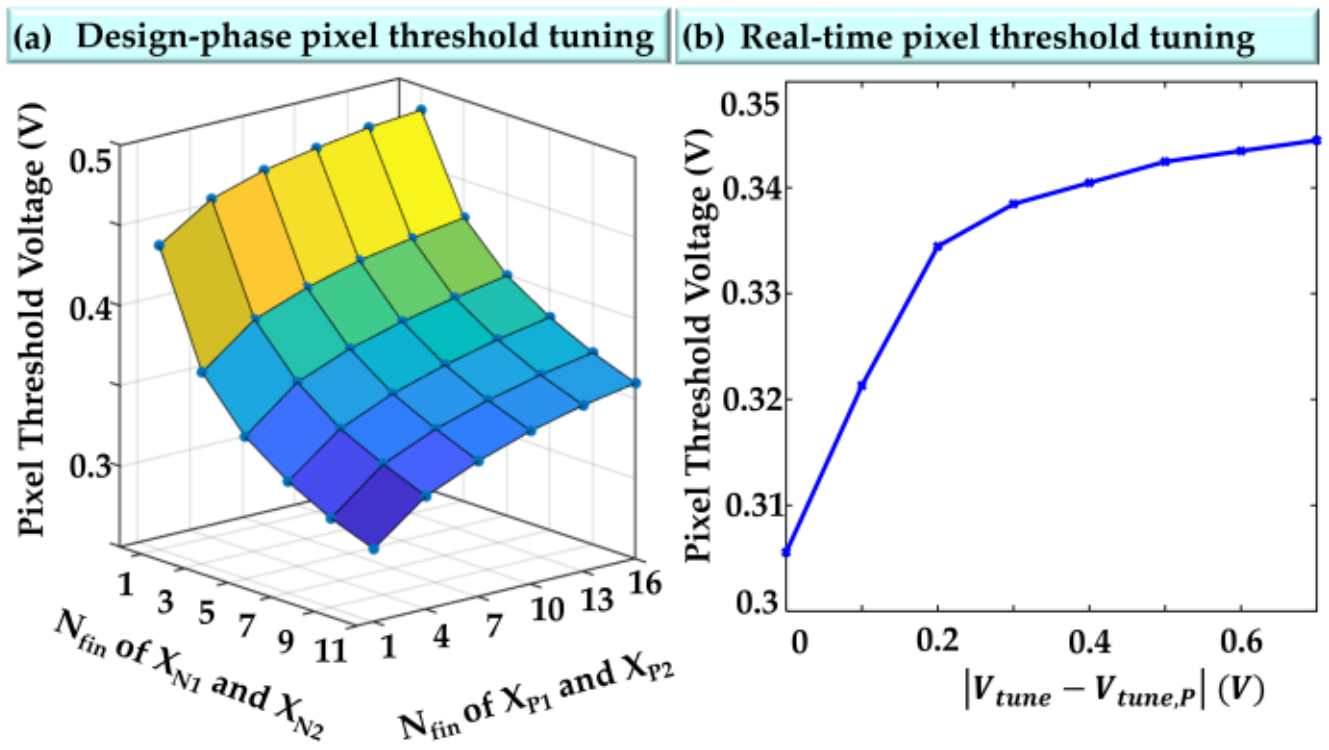

**Fig. 4. Pixel threshold-voltage characteristics. (a)** Design-phase threshold adjustment by varying the fin numbers of transistors $X_{P1}$, $X_{P2}$, $X_{N1}$, and $X_{N2}$, and **(b)** real-time threshold adjustment as a function of the tuning-voltage difference $|V_{tune} - V_{tune,P}|$.

The event-generation behavior consequently depends on the switching point of the thresholding circuit, since this threshold determines when a change in $N_{PD}$ changes $Pix_t$. Section III-C therefore examines the available mechanisms for adjusting this pixel threshold during design and operation.

### *C. Pixel Threshold Characteristics*

The event decision of the IPTCD pixel depends directly on the switching threshold of the thresholding circuit. A transition in $Pix_t$ occurs only when $N_{PD}$ crosses this threshold. We therefore investigate the dependence of the pixel threshold on two parameters: transistor sizing during the design phase and the applied voltages $V_{tune}$ and $V_{tune,P}$ during operation.

At the design level, we tune the threshold by changing the fin numbers of $X_{P1}$, $X_{P2}$, $X_{N1}$, and $X_{N2}$ from their nominal values of four fins for each PMOS and seven fins for each NMOS. Fig. 4(a) shows the resulting threshold variation for different PMOS and NMOS fin configurations. After the transistor dimensions are fixed, the threshold can be further adjusted through $V_{tune}$ and $V_{tune,P}$. This provides a second tuning mechanism without changing the physical device configuration. As shown in Fig. 4(b), the pixel threshold increases with the tuning-voltage difference $|V_{tune} - V_{tune,P}|$.

## IV. ARRAY-LEVEL DESIGN AND FLOORPLAN ESTIMATION

The proposed IPTCD architecture is extended to an array using the two-layer organization introduced in Section III. Layer 1 contains the photodiode and reset transistor $X_R$, while Layer 2 contains the thresholding, storage, change-detection, and output circuitry. Fig. 5(a) and (c) shows the corresponding array-level interconnection. The control and tuning signals are shared across pixels to avoid dedicated control routing for every individual pixel. In Layer 1, RST controls the reset devices associated with the photodiodes. In Layer 2, $T_R$, $V_{tune,P}$, SEL, and $V_{tune}$ are distributed across the corresponding pixel row. The event outputs are routed column-wise as *Evnt(C1), Evnt(C2), Evnt(C3)*, and so on. This organization allows individual rows to be selected while event information is accessed through the corresponding column lines.

The two layers are vertically interconnected through hybrid bonding, which transfers the photodiode signal from Layer 1 to the processing circuitry in Layer 2. We reserve a $0.4\ \mu m \times 0.4\ \mu m$ landing region for this vertical connection [33], [34], [35]. The selected dimension is consistent with previously reported sub-micron Cu-Cu bonding approaches for stacked CMOS image sensors [33], [35], including demonstrations at a 0.4 $\mu m$ bonding pitch [34]. In the proposed two-layer pixel, this landing region serves as the vertical interface between the sensing layer and the computation layer. By moving most of the transistor circuitry to Layer 2, the design leaves a larger fraction of Layer 1 available for the photodiode.

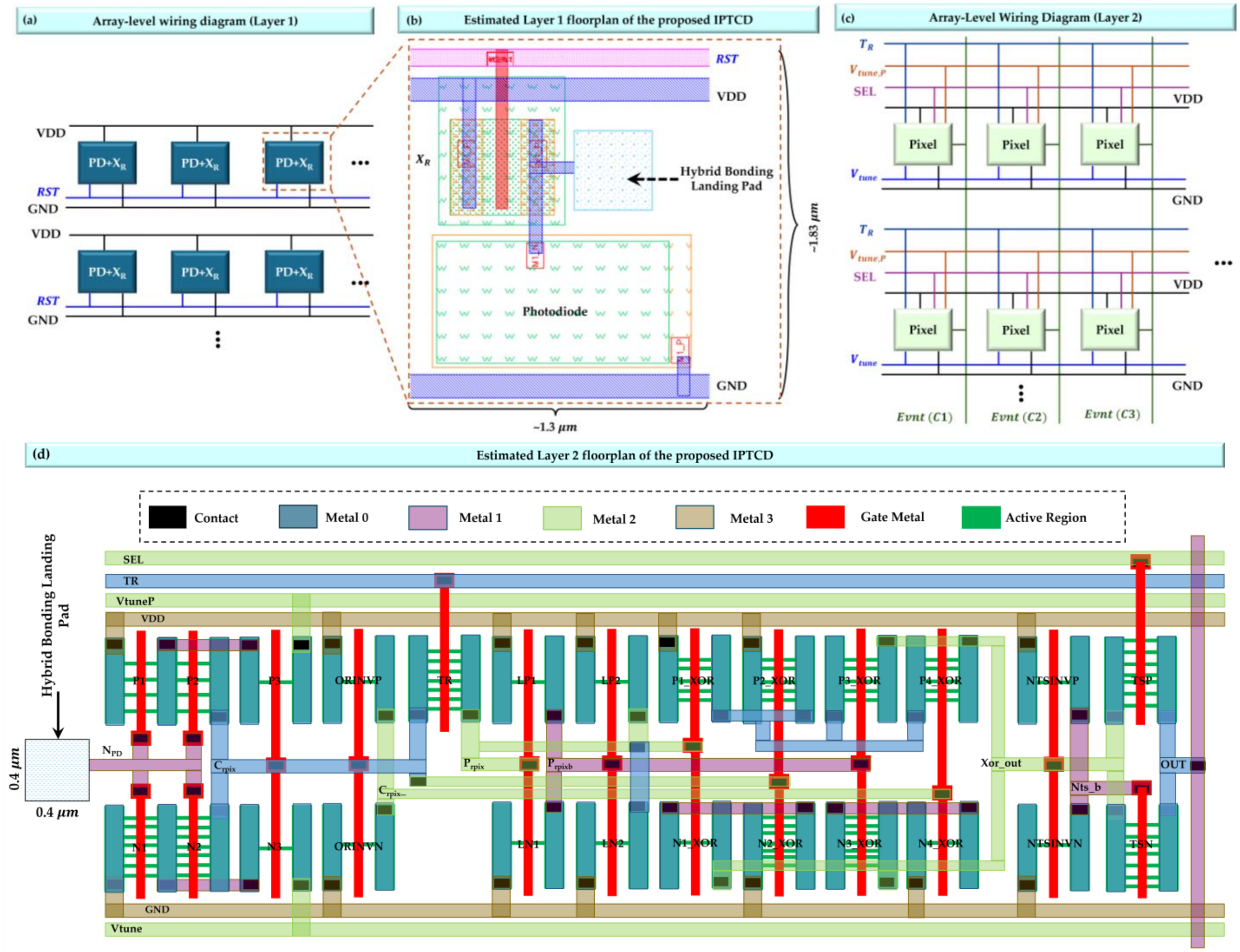

**Fig. 5. Array-level wiring configuration and estimated floorplan. (a)** Layer 1 wiring diagram. **(b)** Estimated Layer 1 floorplan using 65-nm bulk CMOS technology. **(c)** Layer 2 wiring diagram, comprising the IPTCD circuitry with shared control and tuning signals $T_R$, $V_{tune,P}$, SEL, and $V_{tune}$, along with column-wise event outputs *Evnt(C1), Evnt(C2), and Evnt(C3)*. **(d)** Estimated Layer 2 floorplan, using 14-nm FinFET technology, including a hybrid-bonding landing pad for vertical interconnection with Layer 1.

To estimate the physical footprint of the proposed pixel, we construct preliminary floorplans for both layers, as illustrated in Fig. 5(b) and (d). Layer 1 considers a 65-nm bulk CMOS process for the photodiode and reset transistor, while Layer 2 employs pitch parameters representative of 14-nm FinFET technology, using the nominal transistor fin configuration specified in Section III-A. Following the reported scaling values in [36], we use a fin pitch (FP) of 42 nm and a gate pitch (GP) of 70 nm. Although the reported minimum interconnect metal pitch is 52 nm, we assume an effective metal pitch (MP) of 70 nm for the floorplan estimation to account for the different metal layers. The floorplans include the corresponding devices, local interconnects, shared control lines, and the hybrid-bonding landing pads required for vertical interconnections. The final pixel dimensions are determined by taking the maximum width and height of the two layers. As summarized in Table I, the estimated Layer 1 dimensions are 1.38 µm × 1.83 µm, while those of Layer 2 are 1.38 µm × 1.092 µm. Accordingly, the resulting pixel footprint is approximately 2.53 $\mu m^2$. The geometric fill factor is estimated by taking the ratio of the active photodiode area to the total pixel footprint, resulting in approximately 38%. These values represent preliminary geometric estimates.

## V. ENERGY CONSUMPTION & PROCESS VARIATION ANALYSIS

### *A. Simulated Energy Consumption*

We evaluate the energy consumption of the proposed IPTCD circuit using transient HSPICE simulations. For this analysis, we consider four consecutive operating cycles, each including the integration, read, storage, and reset phases. The energy consumed during each cycle is calculated by integrating the instantaneous power drawn from the main supply and threshold-tuning supply over the complete cycle duration. This approach accounts for both switching and non-switching power consumption throughout the sensing operation. We then average the resulting energy values over four consecutive operating cycles to account for different pixel states and temporal-change conditions. The resulting average energy is

**TABLE I: Estimated floorplan results for one pixel.**

| Parameters | Value |
| --- | --- |
| **Technology node** | 65 nm bulk (Layer 1) and<br>14 nm FinFET (Layer 2) |
| **Number of metal layers** | 3 in Layer 1 and 4 in Layer 2 |
| **Layer 2 floorplan width** | 1.38 $\mu m$ |
| **Layer 2 floorplan height** | 1.092 $\mu m$ |
| **Layer 1 floorplan width** | 1.38 $\mu m$ |
| **Layer 1 floorplan height** | 1.83 $\mu m$ |
| **Pixel area** | 2.53 $\mu m^2$ |
| **Active photodiode area** | 0.96 $\mu m^2$ |
| **Geometric fill factor (FF)** | ~38% |

*GP=Gate Pitch, HBLP=Hybrid Bonding Landing Pad, FP=Fin Pitch, MP=Interconnect Metal Pitch

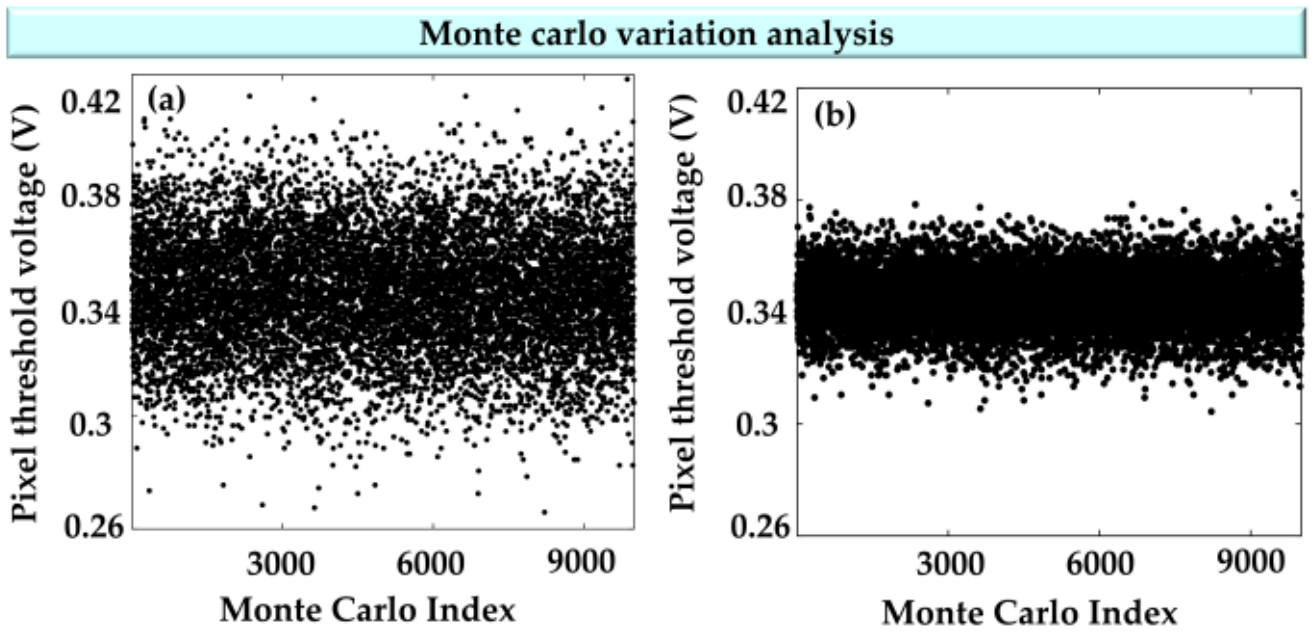

**Fig. 6. Monte Carlo analysis using 10,000 simulation points.** Pixel threshold-voltage distribution considering **(a)** 100 mV threshold-voltage variation for all transistors, and **(b)** 50 mV threshold-voltage variation for all transistors.

**TABLE II: Pixel threshold voltage statistics under process variation.**

| Transistor threshold variation | Pixel threshold voltage | | | |
| --- | --- | --- | --- | --- |
| | **Mean (mV)** | **Max (mV)** | **Min (mV)** | **Std. (mV)** |
| $\pm$100 mV | 344 | 418 | 266 | 20.4 |
| $\pm$50 mV | 344 | 382 | 304.5 | 10.4 |

approximately 78.3 pJ per 18-µs simulated sensing cycle, with an idle-state power of approximately 42 nW per pixel. The frame-averaged pixel power depends on the sensing frequency, operating duty cycle, and idle-state consumption.

### *B. Process Variation Analysis*

We further evaluate the sensitivity of the pixel threshold to device-level process variation using Monte Carlo analysis. For this analysis, we perform DC simulations and track the resulting pixel threshold voltage for each Monte Carlo sample. Fig. 6 presents the resulting pixel-threshold distributions for two variation conditions, where independent random threshold-voltage variations are applied to all transistors in each Monte Carlo run. Fig. 6(a) considers a 100 mV threshold-voltage variation, while Fig. 6(b) considers a reduced variation of 50 mV. We perform 10,000 Monte Carlo samples for each case and record the corresponding pixel threshold voltage. The resulting distributions quantify how transistor-level variation propagates to the effective decision threshold of the IPTCD pixel. The statistical characteristics of the simulated pixel threshold voltage are summarized in Table II.

## VI. Comparison With Prior Work

Table III compares the proposed IPTCD pixel with representative event-detection image-sensor designs reported in the literature. The comparison highlights the tradeoff between compactness, device technology, and architectural complexity. The design in [21] achieves a smaller pixel pitch, but employs a CMOS-plus-PTM implementation and a three-layer structure. PTM-based devices require nonstandard material integration and can introduce additional fabrication complexity and device-variability concerns compared with a CMOS-only implementation. In contrast, the proposed IPTCD pixel realizes the sensing, storage, and event-detection functions using CMOS circuitry within a two-layer organization. The other compared designs [22], [23], [24] use CMOS technology but employ larger pixel dimensions, while the proposed architecture benefits from compact implementation (as a floorplan estimate rather than fabricated silicon) and vertical separation of the sensing and computation functions. Overall, the proposed two-layer IPTCD architecture offers a compact, CMOS-only route to pixel-level temporal-change detection, at the cost of an absolute (rather than contrast-based) threshold and frame-scanned readout.

**TABLE III: Comparison results.**

| | [21] | [23] | [22] | [24] | This work |
| --- | --- | --- | --- | --- | --- |
| **Technology Node (nm)** | 14 | 22 | 28 | 180 | 65/14 |
| **Device Technology** | CMOS+ PTM | CMOS | CMOS | CMOS | CMOS |
| **Pixel Pitch ($\mu m$)** | 0.7 | 2.97 | 4.95 | 18.5 | 1.38 (H)<br>1.83 (V) |
| **Active Photodiode Area ($\mu m^2$)** | <0.49 | - | - | - | ~1 |
| **Number of Layers** | 3 | 2 | 2 | Not stacked | 2 |
| **Fill factor (%)** | - | - | 22 | 22 | 38 |
| **Illumination Type** | BSI | BSI | BSI | FSI | BSI |
| **Implementation** | Simulated | Fabricated | Fabricated | Fabricated | Simulated |

H: horizontal; V: vertical; FSI: front-side illumination; BSI: back-side illumination.

## VII. Conclusion

We presented IPTCD, a CMOS in-pixel event-detection image sensor architecture that integrates sensing, thresholding, state storage, temporal comparison, and event generation within a two-layer pixel structure. By making the temporal-change decision within the pixel, IPTCD reduces the per-pixel information that must be transferred and processed through the conventional image-sensor readout path to a single bit. We also investigated the dependence of the pixel decision threshold on transistor sizing and applied tuning voltages. We organized the architecture into two vertically integrated layers to separate photodetection from most of the event-processing circuitry and preserve a larger portion of the sensing layer for the photodiode. The estimated implementation provides a 38% geometric fill factor, while transient HSPICE simulations indicate an average in-pixel processing energy of approximately 78.3 pJ per 18-µs sensing cycle and an idle-state power of approximately 42 nW per pixel. We further evaluated transistor threshold-voltage variation through Monte Carlo simulations to quantify its effect on the pixel decision threshold, which shows that device-level variation must be accounted for when setting the decision threshold.

# References

[1] G. Gallego *et al.*, “Event-Based Vision: A Survey,” *IEEE Trans. Pattern Anal. Mach. Intell.*, vol. 44, no. 1, pp. 154–180, Jan. 2022, doi: 10.1109/TPAMI.2020.3008413.

[2] P. Lichtsteiner, C. Posch, and T. Delbruck, “A 128 × 128 120 dB 15 μs latency asynchronous temporal contrast vision sensor,” *IEEE J. Solid-State Circuits*, vol. 43, no. 2, pp. 566–576, Feb. 2008, doi: 10.1109/JSSC.2007.914337.

[3] C. Posch, T. Serrano-Gotarredona, B. Linares-Barranco, and T. Delbruck, “Retinomorphic event-based vision sensors: Bioinspired cameras with spiking output,” *Proc. IEEE*, vol. 102, no. 10, pp. 1470–1484, Oct. 2014, doi: 10.1109/JPROC.2014.2346153.

[4] R. Dinaux, N. Wessendorp, J. Dupeyroux, and G. C. H. E. D. Croon, “FAITH: Fast Iterative Half-Plane Focus of Expansion Estimation Using Optic Flow,” *IEEE Robot. Autom. Lett.*, vol. 6, no. 4, pp. 7627–7634, Oct. 2021, doi: 10.1109/LRA.2021.3100153.

[5] M. Monforte, L. Gava, M. Iacono, A. Glover, and C. Bartolozzi, “Fast Trajectory End-Point Prediction with Event Cameras for Reactive Robot Control,” *IEEE Comput. Soc. Conf. Comput. Vis. Pattern Recognit. Work.*, vol. 2023-June, pp. 4036–4044, 2023, doi: 10.1109/CVPRW59228.2023.00422.

[6] S. Ahmad, P. Morerio, and A. Del Bue, “Event Anonymization: Privacy-Preserving Person Re-Identification and Pose Estimation in Event-Based Vision,” *IEEE Access*, vol. 12, pp. 66964–66980, 2024, doi: 10.1109/ACCESS.2024.3399539.

[7] Y. Lu *et al.*, “A Memory-Efficient High-Speed Event-based Object Tracking System,” *Proc. - IEEE Int. Symp. Circuits Syst.*, 2024, doi: 10.1109/ISCAS58744.2024.10558212.

[8] X. Li, S. Yu, Y. Lei, N. Li, and B. Yang, “Intelligent Machinery Fault Diagnosis With Event-Based Camera,” *IEEE Trans. Ind. Informatics*, vol. 20, no. 1, pp. 380–389, Jan. 2024, doi: 10.1109/TII.2023.3262854.

[9] M. M. Islam, M. S. Rahman, H. Heldmyer, S. S. Han, Y. Jung, and T. Roy, “Bio-inspired ‘Self-denoising’ capability of 2D materials incorporated optoelectronic synaptic array,” *npj 2D Mater. Appl. 2024 81*, vol. 8, no. 1, pp. 21-, Mar. 2024, doi: 10.1038/s41699-024-00458-9.

[10] M. Jaklin, D. García-Lesta, P. López, and V. M. Brea, “Global shutter CMOS vision sensors and event cameras for on-chip dynamic information,” *Int. J. Circuit Theory Appl.*, vol. 52, no. 6, pp. 3052–3065, Jun. 2024, doi: 10.1002/CTA.3925.

[11] M. R. I. Udoy, M. M. Islam, A. Jaiswal, and A. Aziz, “Sub-Micron Binary HyperPixel Sensor Circuit: In-Pixel Binarization with Variable Thresholding,” *2024 IEEE Comput. Soc. Annu. Symp. VLSI*, pp. 21–26, Jul. 2024, doi: 10.1109/ISVLSI61997.2024.00016.

[12] R. Xu, Z. Guo, N. Yu, and S. Liu, “A high-speed 13-bit two-step single-slope ADC for large array CMOS image sensors,” *Integration*, vol. 91, pp. 119–125, Jul. 2023, doi: 10.1016/J.VLSI.2023.03.009.

[13] Q. Zhao *et al.*, “A high-speed two-step Flash/single-slope ADC with dual-capacitor bottom-plate boosting for column-parallel CMOS image sensors,” *Integration*, vol. 112, p. 102868, Jan. 2027, doi: 10.1016/J.VLSI.2026.102868.

[14] M. R. I. Udoy, D. Ferrer, W. Li, K. Ni, and A. Aziz, “Multidomain FeFET-Based Pixel for In-Sensor Multiply-and-Accumulate Operations,” *IEEE Trans. Electron Devices*, 2025, doi: 10.1109/TED.2025.3615918.

[15] M. Gottardi *et al.*, “A 500 × 500 Pixel Image Sensor With Multiple Regions of Interest for Center of Mass-Based Event Detection,” *IEEE Sens. J.*, vol. 24, no. 20, pp. 32043–32052, 2024, doi: 10.1109/JSEN.2024.3451019.

[16] M. R. I. Udoy, S. Alam, M. M. Islam, A. Jaiswal, and A. Aziz, “A Review of Digital Pixel Sensors,” *IEEE Access*, vol. 13, pp. 8533–8551, 2025, doi: 10.1109/ACCESS.2025.3526879.

[17] Y. Kim *et al.*, “In-sensor analog optoelectronic processing of concurrent event and memory signals for dynamic vision sensing,” *Nat. Commun. 2025 171*, vol. 17, no. 1, pp. 1250-, Dec. 2025, doi: 10.1038/s41467-025-68013-8.

[18] M. R. I. Udoy, M. M. Islam, G. Rose, and A. Aziz, “Inter-Pixel Binary Edge-Detection (IPBED) Array,” *2026 27th Int. Symp. Qual. Electron. Des.*, pp. 1–8, Apr. 2026, doi: 10.1109/ISQED69900.2026.11534704.

[19] D. Gehrig and D. Scaramuzza, “Low-latency automotive vision with event cameras,” *Nat. 2024 6298014*, vol. 629, no. 8014, pp. 1034–1040, May 2024, doi: 10.1038/s41586-024-07409-w.

[20] M. R. I. Udoy, S. K. Gupta, D. Jariwala, and A. Aziz, “STEMPix: A Phase-Transition-Material-Based Pixel Sensor for Resolving Edge-Movement Direction,” Sep. 2026, Accessed: Sep. 13, 2026. [Online]. Available: https://arxiv.org/pdf/2609.04435

[21] M. R. I. Udoy, C. Schuman, G. Rose, and A. Aziz, “Event Detection Pixel Sensor (EDPS) Circuit Using Phase Transition Material,” *2025 Device Res. Conf.*, pp. 1–2, Jun. 2025, doi: 10.1109/DRC66027.2025.11105748.

[22] Y. Suh *et al.*, “A 1280x960 dynamic vision sensor with a 4.95-μm pixel pitch and motion artifact minimization,” *Proc. - IEEE Int. Symp. Circuits Syst.*, vol. 2020-October, 2020, doi: 10.1109/ISCAS45731.2020.9180436/VIDEO.

[23] A. Niwa *et al.*, “A 2.97μm-Pitch Event-Based Vision Sensor with Shared Pixel Front-End Circuitry and Low-Noise Intensity Readout Mode,” *Dig. Tech. Pap. - IEEE Int. Solid-State Circuits Conf.*, vol. 2023-Febru, pp. 94–96, 2023, doi: 10.1109/ISSCC42615.2023.10067566.

[24] C. Brandli, R. Berner, M. Yang, S. C. Liu, and T. Delbruck, “A 240 × 180 130 dB 3 μs latency global shutter spatiotemporal vision sensor,” *IEEE J. Solid-State Circuits*, vol. 49, no. 10, pp. 2333–2341, Oct. 2014, doi: 10.1109/JSSC.2014.2342715.

[25] H. Zhang, L. Bose, J. Chen, P. Dudek, and W. Mayol-Cuevas, “Focal Plane Visual Feature Generation and Matching on a Pixel Processor Array,” *Proc. IEEE Int. Conf. Comput. Vis.*, pp. 29031–29039, 2025, doi: 10.1109/ICCV51701.2025.02696.

[26] H. M. So, L. Bose, P. Dudek, and G. Wetzstein, “PixelRNN: In-pixel Recurrent Neural Networks for End-to-end-optimized Perception with Neural Sensors,” *Proc. IEEE Comput. Soc. Conf. Comput. Vis. Pattern Recognit.*, pp. 25233–25244, 2024, doi: 10.1109/CVPR52733.2024.02384.

[27] M. R. I. Udoy, M. M. Islam, E. Johnson, and A. Aziz, “In-pixel foreground and contrast enhancement circuits with customizable mapping,” *Sci. Reports 2025 151*, vol. 15, no. 1, pp. 1–10, Jan. 2025, doi: 10.1038/s41598-025-87965-x.

[28] J. Cheng *et al.*, “Efficient Parallel ILU Factorization and Forward/Backward Substitution with Application to Large-Scale Nonlinear Circuit Simulation,” *ACM Trans. Des. Autom. Electron. Syst.*, vol. 31, no. 3, p. 55, May 2026, doi: 10.1145/3787469.

[29] M. Kwon *et al.*, “A low-power 65/14nm stacked CMOS image sensor,” *Proc. - IEEE Int. Symp. Circuits Syst.*, vol. 2020-October, 2020, doi: 10.1109/ISCAS45731.2020.9180435/VIDEO.

[30] W. Zhao and Y. Cao, “Predictive technology model for nano-CMOS design exploration,” *ACM J. Emerg. Technol. Comput. Syst.*, vol. 3, no. 1, Apr. 2007, doi: 10.1145/1229175.1229176.

[31] K. Kushida *et al.*, “A 0.7V single-supply SRAM with 0.495um2 cell in 65nm technology utilizing self-write-back sense amplifier and cascaded bit line scheme,” *IEEE Symp. VLSI Circuits, Dig. Tech. Pap.*, pp. 46–47, 2008, doi: 10.1109/VLSIC.2008.4585946.

[32] A. Steegen *et al.*, “65nm CMOS technology for low power applications,” *Tech. Dig. - Int. Electron Devices Meet. IEDM*, vol. 2005, pp. 64–67, 2005, doi: 10.1109/IEDM.2005.1609267.

[33] G. D. R. Lee *et al.*, “A 0.5μm Pixel 3-layer Stacked CMOS Image Sensor with Deep Contact and In-pixel Cu-Cu Bonding Technology,” *Tech. Dig. - Int. Electron Devices Meet. IEDM*, 2023, doi: 10.1109/IEDM45741.2023.10413687.

[34] Y. Ikegami *et al.*, “Study of Ultra-Fine 0.4 μm Pitch Wafer-to-Wafer Hybrid Bonding and Impact of Bonding Misalignment,” *Proc. - Electron. Components Technol. Conf.*, pp. 299–304, 2024, doi: 10.1109/ECTC51529.2024.00056.

[35] Y. Kagawa *et al.*, “An Advanced CuCu Hybrid Bonding for Novel Stacked CMOS Image Sensor,” *2018 IEEE Electron Devices Technol. Manuf. Conf. EDTM 2018 - Proc.*, pp. 65–67, Jul. 2018, doi: 10.1109/EDTM.2018.8421453.

[36] S. Natarajan *et al.*, “A 14nm logic technology featuring 2nd-generation FinFET, air-gapped interconnects, self-aligned double patterning and a 0.0588 μm2 SRAM cell size,” *Tech. Dig. - Int. Electron Devices Meet. IEDM*, vol. 2015-Febru, no. February, pp. 3.7.1-3.7.3, Feb. 2015, doi: 10.1109/IEDM.2014.7046976.